\documentclass[pdflatex,sn-nature]{sn-jnl}

\usepackage{graphicx}
\usepackage{amsmath,amssymb}
\usepackage{booktabs}
\usepackage{array}
\usepackage{tabularx}
\usepackage{multirow}
\usepackage{url}

\setcitestyle{numbers}
\makeatletter
\def\NAT@sort{\z@}
\def\NAT@cmprs{\z@}
\makeatother

\begin{document}

\title[Teacher-audited multi-agent perturbation prediction]{PerturbScope: A Teacher-Audited Multi-Agent System for Single-Cell Perturbation Prediction}

\author[1]{\fnm{Haojie} \sur{Yang}}\email{haojae@tju.edu.cn}
\author*[1]{\fnm{Ran} \sur{Su}}\email{ran.su@tju.edu.cn}

\affil*[1]{\orgdiv{College of Intelligence and Computing}, \orgname{Tianjin University}, \orgaddress{\city{Tianjin}, \country{China}}}

\abstract{Single-cell perturbation screens measure how compounds reshape transcription, yet profiling every drug across doses and contexts is impractical. Models must therefore predict responses to compounds absent from training, for which molecular fingerprints do not encode pharmacological meaning. PerturbScope is a teacher-audited multi-agent system that separates drug-knowledge construction from numerical prediction. Chemist, Pharmacologist, and Cartographer agents built on Qwen3.5-9B compile each compound into a structured Drug Knowledge Capsule, and a GPT-5.5 teacher audits every capsule against a fixed schema, returning field-level revisions. No language model receives treated expression, response labels, fold predictions, or evaluation metrics. A prior-plus-residual predictor combines the audited capsule with molecular fingerprints, matched-control expression, dose, and duration to estimate a 3,000-gene perturbation delta. On three held-out benchmarks, PerturbScope reaches delta Pearson correlations of 0.3544, 0.3972 and 0.8444 over differentially expressed genes, exceeding the strongest evaluated baselines. Response direction, pathway signs, and dose ordering are recovered more reliably than amplitude, and an external drug-sensitivity comparison marks the calibration boundary. Every pharmacological claim remains inspectable before it shapes a prediction.}


\maketitle

\section{Introduction}

Single-cell perturbation screens measure how a compound changes transcription in a defined cellular state \cite{peidli2024scperturb,wei2024perturbase}. Their breadth is valuable, yet profiling every compound across doses, durations, and cell contexts is expensive. Virtual-cell models are intended to fill part of this gap by predicting a response from the perturbation and the state of the cell \cite{bunne2024virtualcell,roohani2025vcc,ma2025aivirtual,rood2024pcta}. A meaningful test withholds a perturbation from training. Random cell splits can place the same compound in both partitions, whereas a compound-disjoint split asks whether a model transfers to an intervention without its measured response \cite{wu2025perturbench,vinas2025systema,ahlmanneltze2025baselines,wong2025simple}.

\begin{figure}[t!]
\centering
\includegraphics[width=\textwidth]{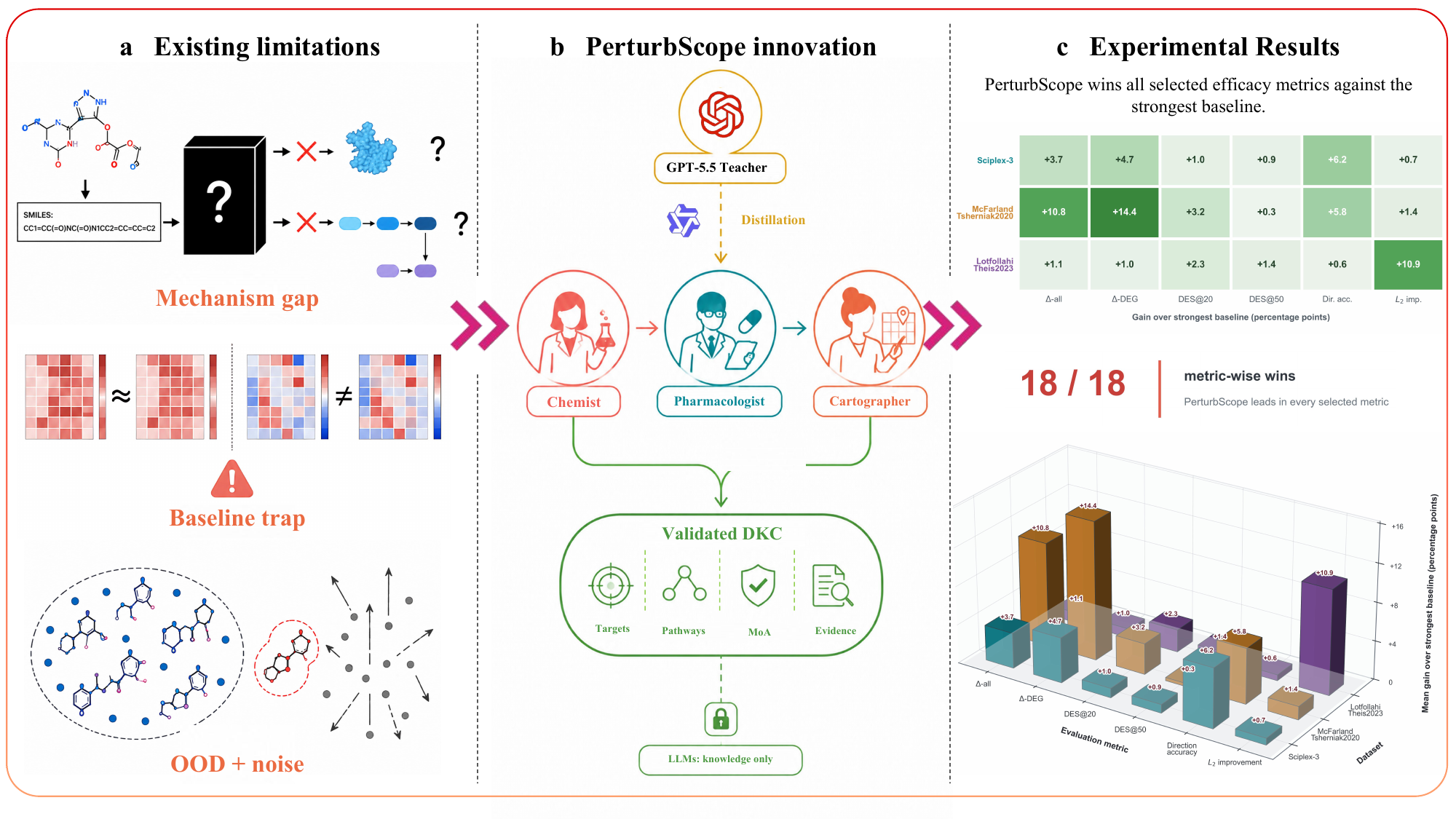}
\caption{PerturbScope motivation and knowledge boundary. Panels a and b depict the mechanism gap in held-out drug prediction, the baseline-dominated nature of absolute expression, and the teacher-guided construction of a Drug Knowledge Capsule. Panel c reports percentage-point gains over the strongest evaluated external baseline for delta-all, delta-DEG, DES20, DES50, direction accuracy, and L2 improvement across three benchmarks. The 18 displayed comparisons are selected efficacy metrics rather than the complete evaluation set. The MCFT2020 comparison in this panel uses the best PerturbScope fold against an external five-fold baseline summary and is not a symmetric five-fold comparison.}
\label{fig:motivation}
\end{figure}

The prediction target determines what a benchmark measures. A treated profile is dominated by the baseline state for many genes, so a model can reach a plausible absolute-expression correlation while missing the smaller treatment-dependent change. The quantity that must transfer to an unseen intervention is the perturbation delta, the shift of the treated profile away from its matched control. This delta carries distinct signals: which genes respond, in which direction, and with what amplitude. A single aggregate correlation does not distinguish these properties \cite{zhu2025auprc,nadig2025de}.

Existing approaches impose useful but different biases. CPA models compositional effects, chemCPA adds chemical structure, and GEARS uses graph relations for genetic perturbations \cite{lotfollahi2023predicting,hetzel2022chemcpa,roohani2023gears}. Generative, transport-based, attention-based, and probabilistic formulations model the response distribution directly \cite{qi2024prnet,bunne2023learning,yu2025perturbnet,wei2022scpregan,kana2023scvidr,jiang2024scpram,xing2025gperturb}. TxPert introduces biochemical relations through knowledge graphs \cite{wenkel2026txpert}, and perturbational expression profiles also support mechanism-of-action analysis and quantitative drug modelling \cite{szalai2023profiles}. Across these designs, the compound itself is usually represented by its structure or a learned embedding. Such a representation captures chemical identity and local similarity, but it does not necessarily encode target engagement, pathway direction, evidence quality, or the mechanism that is relevant in a particular cell state. When the test compound is absent from the training responses, the model therefore faces a semantic cold start.

\begin{figure}[t!]
\centering
\makebox[\textwidth][c]{\includegraphics[width=1.16\textwidth]{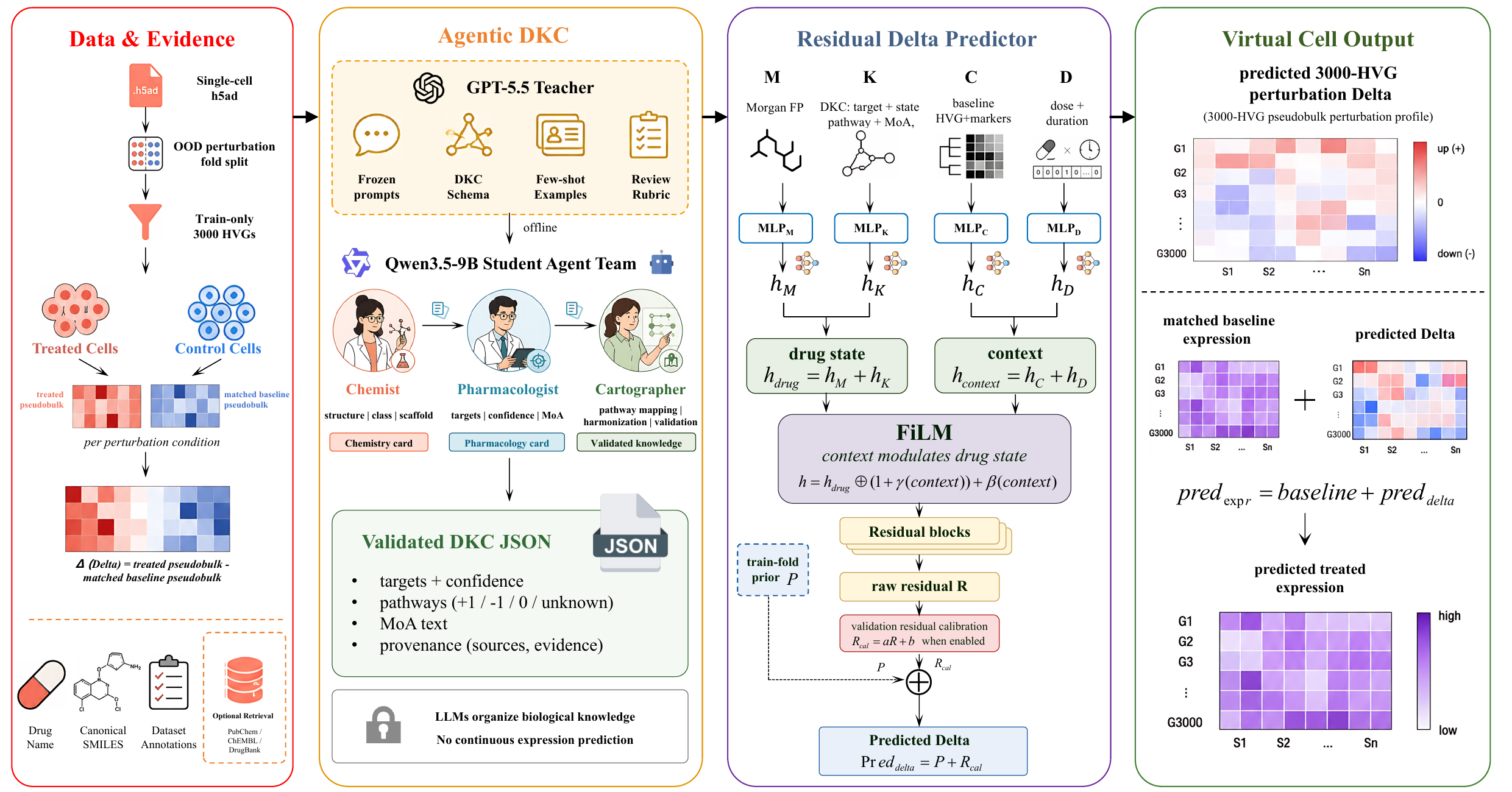}}
\caption{PerturbScope architecture and no-leakage data flow. Fold-specific treated and matched-control pseudobulk profiles define a 3,000-gene delta target. An audited DKC, a Morgan fingerprint, matched-control expression, dose, and duration enter independent feature channels. Molecular and knowledge features form the drug state, while baseline and dose-duration features form the context state. FiLM modulates the drug state with the context state before residual prediction. A validation-fitted affine transformation calibrates the raw residual when enabled, and the calibrated residual is added to the train-fold prior to produce the predicted delta. Adding this delta to the matched baseline reconstructs the treated profile. Language models are restricted to knowledge inputs and do not receive treated expression, delta labels, predictions, or evaluation metrics.}
\label{fig:model}
\end{figure}

Two developments from the language-model literature point to a narrower role for these models in perturbation prediction. Single-cell foundation models pretrained on large transcriptomic corpora learn broad regulatory representations \cite{cui2024scgpt,hao2024scfoundation,theodoris2023geneformer,yang2024genecompass,zeng2025cellfm,kalfon2025scprint}, yet scale by itself does not guarantee reliable zero-shot transfer \cite{kedzierska2025zeroshot}. Tool-augmented and autonomous chemistry systems show that language models can execute constrained scientific workflows when their output is structured and verifiable \cite{bran2024chemcrow,boiko2023coscientist,lee2025cladd}. Directly asking a language model to emit thousands of expression values, however, mixes pharmacological assertions with numerical regression. The resulting values are difficult to calibrate across dose and context, and the provenance of a claimed mechanism is hard to inspect. A constrained knowledge interface, in which the language model contributes structured pharmacological statements rather than expression values, offers a more testable role.

PerturbScope implements this interface with two linked components. Three student agents built on Qwen3.5-9B, the Chemist, the Pharmacologist, and the Cartographer, compile each compound into a Drug Knowledge Capsule, or DKC, that records targets, signed pathways, a mechanism narrative, confidence, and provenance. A GPT-5.5 teacher audits every capsule against a fixed schema and returns field-level revision instructions. Deterministic merging, normalization, and validation then produce the final capsule, which is cached per compound. A numerical predictor combines the audited capsule with molecular structure, matched-control expression, dose, and duration, and predicts a residual around a train-fold prior rather than relearning the shared response from scratch. The language models are isolated from treated expression, pseudobulk delta labels, fold predictions, and evaluation metrics, so the evidence behind each prediction remains inspectable before any response-derived quantity enters the system.

This study evaluates the design on three benchmarks that probe different transfer settings. SciPlex3 and MCFT2020 use compound-disjoint held-out drugs. LT2023 holds out perturbation identities that include two-agent combinations, and a held-out combination can share a component with training data, so it measures held-out perturbation and combination prediction rather than component-disjoint unseen-drug generalization. Related disease-specific generative models connect cellular dynamics to in silico drug screening \cite{zheng2025unagi}, but their evaluation target differs from compound-disjoint transcriptome prediction. Beyond aggregate correlation, the analyses examine gene-level fidelity, pathway agreement, dose ordering, cell-context ranking, external drug-sensitivity association, and the audit trail itself. Mechanistic links are treated as evidence-bearing hypotheses, not as causal discoveries.

\section{Results}

\subsection{Separating pharmacological knowledge from numerical prediction}

A molecular representation alone can leave the mechanism of an unseen compound under-specified, while a predictor trained on absolute expression can be dominated by the cell baseline (Fig.~\ref{fig:motivation}). PerturbScope assigns the language models a knowledge-only role. The Chemist, Pharmacologist, and Cartographer agents produce a capsule with typed fields, and a GPT-5.5 teacher checks the fields against a fixed vocabulary and review rubric (Supplementary Note 3 and Supplementary Tables S6 to S8). The capsule contains qualitative context notes but no expression values. Panel c of Fig.~\ref{fig:motivation} summarizes selected comparisons with the strongest evaluated baseline; these comparisons are descriptive because one MCFT2020 panel uses the best PerturbScope fold against an external five-fold baseline summary.

Fig.~\ref{fig:model} defines the full data boundary. Raw single-cell counts are normalized and aggregated into treated and matched-control pseudobulk profiles inside each fold. The DKC is generated from canonical SMILES and permitted dataset annotations, and the numerical model receives the resulting capsule together with molecular, cellular, and treatment features. The output is a 3,000-gene delta that is added to the matched baseline. No language-model input contains a treated profile, a delta label, a fold prediction, or an evaluation metric (Supplementary Note 2). Online PubChem, ChEMBL, and DrugBank retrieval was disabled in the reported configurations, so the experiment tests a knowledge-augmented predictor with the available metadata rather than an online retrieval system. All held-out tests below operate within this boundary.

\subsection{Benchmark atlas and held-out performance}

\begin{figure}[htbp]
\centering
\includegraphics[width=\textwidth]{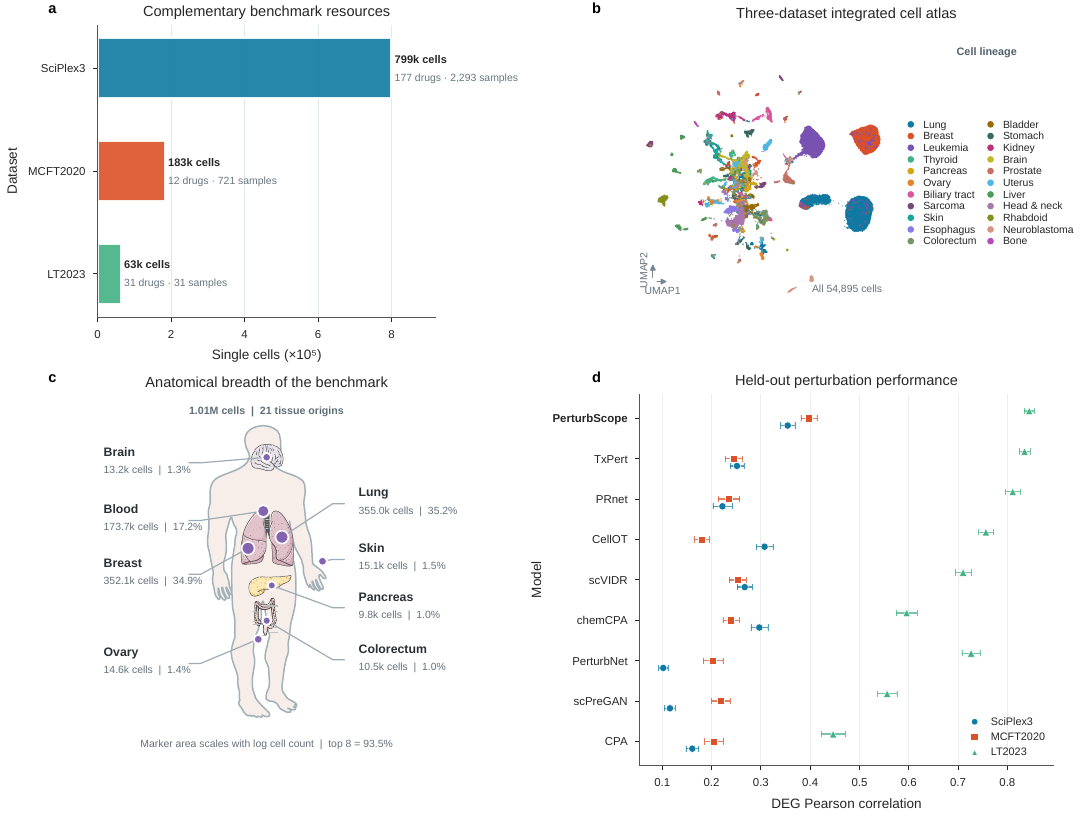}
\caption{Benchmark scale, cellular diversity, and predictive performance. Panel a shows raw single-cell counts for SciPlex3, MCFT2020, and LT2023, with 799,317, 182,875, and 63,430 cells, respectively. Panel b shows a harmonized UMAP of 54,895 sampled cells, including 18,000 SciPlex3 cells, 28,895 MCFT2020 cells, and 8,000 LT2023 cells. Twenty-two lineage colours and dataset-specific marker shapes are defined in the archived colour key. Panel c shows the anatomical distribution of 1.01 million annotated cells across 21 tissue origins. The eight directly labelled origins contain 943,988 cells, or 93.5 percent of the annotated total; the anatomical drawing is for orientation and is not a quantitative measurement. Panel d shows five-fold mean DEG Pearson correlations and fold standard deviations for nine models. SciPlex3 and MCFT2020 use compound-disjoint held-out drugs, whereas LT2023 holds out perturbations or combinations while allowing shared components.}
\label{fig:atlas}
\end{figure}

The evaluation uses three benchmarks with different experimental geometries (Fig.~\ref{fig:atlas}; Supplementary Note 1, Supplementary Tables S1 and S2, Supplementary Figs. S1 and S2). SciPlex3 contains 799,317 cells, three cell lines, four baseline contexts, 177 single-agent perturbations, and 2,293 condition-level samples. MCFT2020 contains 182,875 cells, 141 cell lines, 165 contexts, 12 single-agent perturbations, and 721 conditions. LT2023 contains 63,430 cells in one A549 context, with six single agents and 25 two-agent combinations across 31 conditions. The combined collection contains 1,045,622 raw cells. A harmonized atlas of 54,895 sampled cells retains lineage structure across datasets, and the pooled annotations span 21 tissue origins. The eight largest labelled origins contain 943,988 cells, or 93.5 percent of the annotated total.

The primary held-out comparison applies the same evaluation definitions across methods (Fig.~\ref{fig:atlas}d and Table~\ref{tab:main}; Supplementary Note 8 and Supplementary Tables S13 and S14). PerturbScope reaches delta-DEG Pearson correlations of 0.3544 with fold standard deviation 0.0143 on SciPlex3, 0.3972 with fold standard deviation 0.0163 on MCFT2020, and 0.8444 with fold standard deviation 0.0104 on LT2023. The strongest comparator by this metric is CellOT on SciPlex3 at 0.3075, scVIDR on MCFT2020 at 0.2528, and TxPert on LT2023 at 0.8348. The corresponding gains are 0.0469, 0.1444, and 0.0096. The MCFT2020 gain follows the same split and metric definition as Table~\ref{tab:main}; the single-fold comparison displayed in Fig.~\ref{fig:motivation} is a separate visualization.

The remaining metrics clarify the response geometry. SciPlex3 has direction accuracy of 0.7906, DES50 of 0.2584, MSE of 0.0034, and a variance ratio of 0.2322. MCFT2020 has direction accuracy of 0.7400, DES50 of 0.3000, MSE of 0.0104, and an L2 improvement of 0.0066 over the no-change predictor. LT2023 has direction accuracy of 0.9908, DES50 of 0.7024, MSE of 0.0035, and an L2 improvement of 0.7483. The low variance ratios on the first two benchmarks indicate conservative response amplitudes even when direction and gene ranking are recovered. The LT2023 values are not evidence for component-disjoint generalization because a held-out combination may share a component with training data. These aggregate values do not show where the model succeeds or fails at the level of individual genes and conditions.

\begin{table}[htbp]
\centering
\footnotesize
\setlength{\tabcolsep}{4.8pt}
\renewcommand{\arraystretch}{1.02}
\begin{tabular}{@{}llccc@{}}
\toprule
Dataset & Method & $\rho_{\mathrm{DEG}}$ & DES50 & MSE\\
\midrule
\multirow{9}{*}{SciPlex3}
& PerturbScope & \textbf{.3544$\pm$.0143} & \textbf{.2584$\pm$.0106} & \textbf{.0034$\pm$.0003}\\
& PRnet & .2220$\pm$.0197 & .1305$\pm$.0135 & .0057$\pm$.0006\\
& CPA & .1609$\pm$.0129 & .2376$\pm$.0184 & .0047$\pm$.0005\\
& chemCPA & .2969$\pm$.0174 & .2260$\pm$.0121 & .0035$\pm$.0004\\
& CellOT & .3075$\pm$.0165 & .2495$\pm$.0119 & \textbf{.0034$\pm$.0002}\\
& PerturbNet & .1019$\pm$.0093 & .2494$\pm$.0212 & .0124$\pm$.0011\\
& scPreGAN & .1156$\pm$.0112 & .1942$\pm$.0163 & .0084$\pm$.0009\\
& scVIDR & .2672$\pm$.0151 & .2352$\pm$.0146 & .0037$\pm$.0003\\
& TxPert & .2515$\pm$.0138 & .1903$\pm$.0116 & .0036$\pm$.0003\\
\midrule
\multirow{9}{*}{MCFT2020}
& PerturbScope & \textbf{.3972$\pm$.0163} & \textbf{.3000$\pm$.0123} & \textbf{.0104$\pm$.0007}\\
& PRnet & .2351$\pm$.0216 & .2789$\pm$.0172 & .0456$\pm$.0052\\
& CPA & .2045$\pm$.0187 & .2813$\pm$.0191 & .0434$\pm$.0019\\
& chemCPA & .2395$\pm$.0167 & .2967$\pm$.0182 & .0391$\pm$.0038\\
& CellOT & .1798$\pm$.0156 & .0663$\pm$.0078 & .0199$\pm$.0026\\
& PerturbNet & .2028$\pm$.0199 & .2706$\pm$.0208 & .1039$\pm$.0064\\
& scPreGAN & .2186$\pm$.0185 & .2416$\pm$.0173 & .0398$\pm$.0031\\
& scVIDR & .2528$\pm$.0171 & .2741$\pm$.0161 & .0232$\pm$.0011\\
& TxPert & .2447$\pm$.0174 & .2561$\pm$.0144 & .0171$\pm$.0023\\
\midrule
\multirow{9}{*}{LT2023}
& PerturbScope & \textbf{.8444$\pm$.0104} & \textbf{.7024$\pm$.0111} & \textbf{.0035$\pm$.0003}\\
& PRnet & .8108$\pm$.0152 & .6885$\pm$.0169 & .0059$\pm$.0008\\
& CPA & .4467$\pm$.0238 & .3459$\pm$.0197 & .0238$\pm$.0014\\
& chemCPA & .5958$\pm$.0211 & .3865$\pm$.0182 & .0231$\pm$.0021\\
& CellOT & .7564$\pm$.0146 & .5580$\pm$.0189 & .0146$\pm$.0009\\
& PerturbNet & .7264$\pm$.0186 & .5284$\pm$.0206 & .0211$\pm$.0029\\
& scPreGAN & .5561$\pm$.0198 & .4133$\pm$.0202 & .0287$\pm$.0017\\
& scVIDR & .7103$\pm$.0163 & .5273$\pm$.0177 & .0155$\pm$.0013\\
& TxPert & .8348$\pm$.0107 & .6884$\pm$.0124 & .0100$\pm$.0007\\
\bottomrule
\end{tabular}
\caption{Cross-dataset held-out performance. Entries are five-fold means and fold standard deviations. $\rho_{\mathrm{DEG}}$ is the per-condition Pearson correlation over the fold-defined DEG mask, DES50 is top-50 absolute-delta set overlap, and MSE is the global delta mean squared error. The SciPlex3 and MCFT2020 splits are compound-disjoint; LT2023 is a held-out perturbation and combination split with shared components permitted. All values use the common five-fold evaluation record.}
\label{tab:main}
\end{table}

\subsection{Response recovery across genes and conditions}

\begin{figure}[htbp]
\centering
\includegraphics[width=\textwidth]{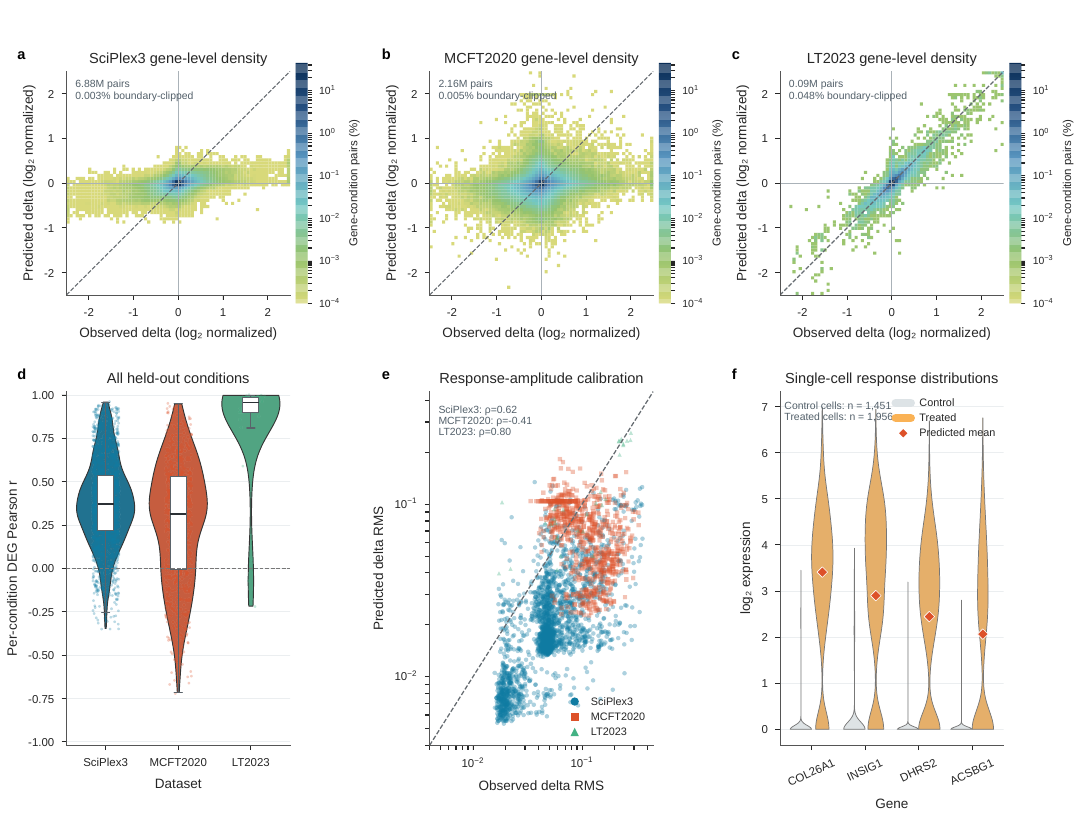}
\caption{Gene-level fidelity across held-out perturbations. Panels a-c show joint densities for every held-out gene-condition pair in SciPlex3, MCFT2020, and LT2023, containing 6.879 million, 2.163 million, and 93,000 pairs, respectively. Values outside -2.5 to 2.5 are retained in boundary bins, and the clipped fraction is printed. Grey dashed lines mark identity. Panel d shows per-condition DEG Pearson correlations for all 3,045 held-out conditions. Violin width represents density, boxes show the median and interquartile range, whiskers extend to 1.5 times the interquartile range, and every condition is overlaid as a point. Panel e compares observed and predicted RMS delta on logarithmic axes. Spearman correlations are 0.62 for SciPlex3, $-0.41$ for MCFT2020, and 0.80 for LT2023; the negative MCFT2020 value indicates unresolved amplitude ranking. Panel f shows single-cell log2-expression distributions for four genes after Dasatinib plus Panobinostat. Grey and amber violins contain 1,451 control cells and 1,956 treated cells per gene; vermilion diamonds denote predicted treated pseudobulk means. Source tables retain density bins, clipping totals, condition metrics, single-cell values, and prediction overlays.}
\label{fig:gene}
\end{figure}

Recovery was assessed without selecting favourable conditions (Fig.~\ref{fig:gene}; Supplementary Figs. S4 and S5). The joint densities include 6.879 million gene-condition pairs in SciPlex3, 2.163 million in MCFT2020, and 93,000 in LT2023. Density is concentrated near zero, as expected for a transcriptome with many weak changes, while concordant positive and negative regions remain visible. The per-condition DEG correlations display all 3,045 held-out conditions. The distributions are predominantly positive for SciPlex3 and MCFT2020 and are concentrated near one for LT2023.

Observed and predicted delta RMS amplitudes are dataset-dependent. Spearman correlations are 0.62 for SciPlex3, $-0.41$ for MCFT2020, and 0.80 for LT2023. The negative MCFT2020 association indicates unresolved amplitude ranking rather than successful transfer. Many points lie below the identity line, which is consistent with the variance ratios in Table~\ref{tab:main} and indicates conservative amplitude estimates (Supplementary Note 9 and Supplementary Figs. S8 and S9). The single-cell overlay is a display reference rather than an evaluation and is interpreted at the level of means. For the LT2023 condition Dasatinib plus Panobinostat, Fig.~\ref{fig:gene}f shows four genes from a curated panel. The predicted treated means for COL26A1, INSIG1, DHRS2, and ACSBG1 are 3.410, 2.900, 2.445, and 2.065, whereas the observed treated means are 3.101, 3.098, 2.442, and 1.945. The predicted markers are pseudobulk means placed within observed single-cell distributions; they are not samples from a predicted single-cell distribution (Supplementary Figs. S6 and S7). The same held-out predictions can be compared with the drug knowledge recorded in each capsule.

\subsection{Pathway and gene evidence remains traceable}

\begin{figure}[htbp]
\centering
\includegraphics[width=\textwidth]{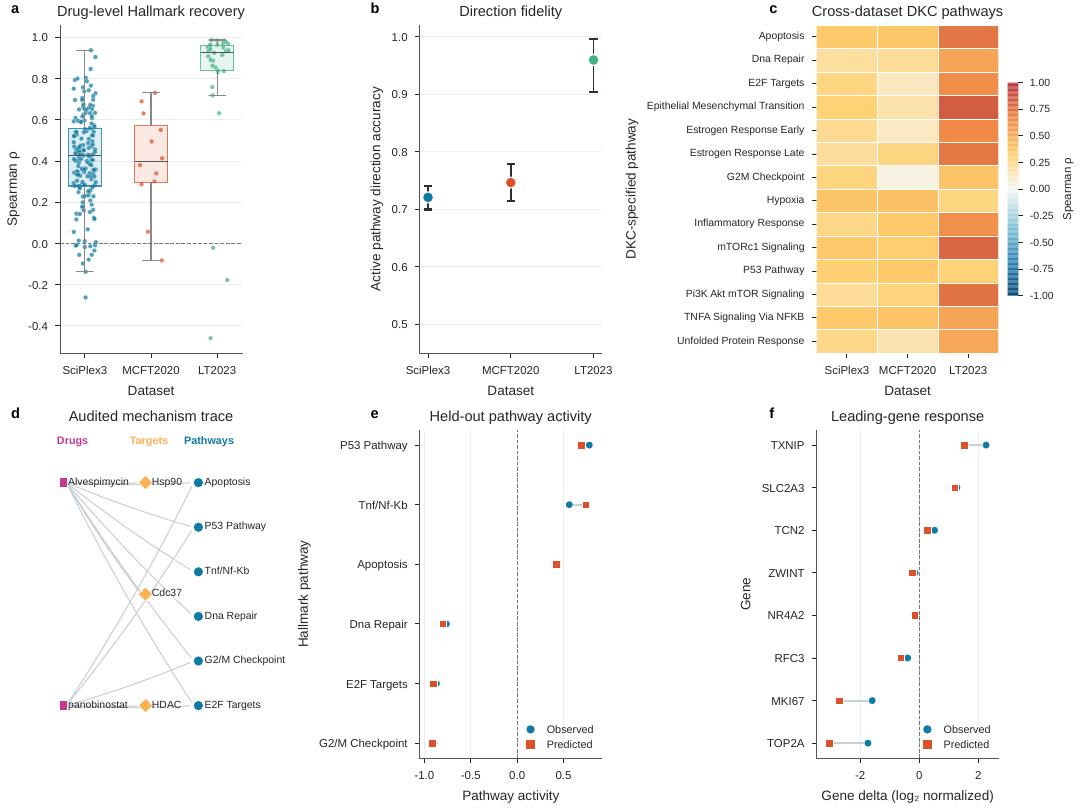}
\caption{Associations between audited drug knowledge and response structure. Panel a shows drug-level Hallmark Spearman correlations for 177 SciPlex3 drugs, 12 MCFT2020 drugs, and 31 LT2023 perturbations. Mean correlations are 0.4067, 0.3997, and 0.7943. Panel b shows active-pathway direction accuracy with 95 percent intervals from 5,000 drug-level bootstrap resamples. Values are 0.7206, 0.7463, and 0.9596. Panel c contains the 14 DKC-specified Hallmark pathways that meet the prespecified coverage rule in all three datasets. Low-coverage pathways are retained as excluded records and are not imputed. Panel d traces the held-out Alvespimycin plus Panobinostat combination through components, targets, and signed pathways. Grey links are archived evidence assertions, gene-set memberships, or statistical associations, not causal edges. Panels e and f compare observed and predicted activity for six pathways and delta values for eight leading genes. Circles denote observed values, squares denote predicted values, and grey segments join paired values. Source tables retain drug estimates, bootstrap intervals, eligibility records, evidence edges, and paired response values.}
\label{fig:mechanism}
\end{figure}

The DKC is generated before the numerical prediction, so its targets and signed pathways can be compared with response-derived summaries without being presented as post hoc causal explanations \cite{dong2023cinemaot}. Figure~\ref{fig:mechanism}a reports drug-level Hallmark Spearman correlations for all 177 SciPlex3 drugs, 12 MCFT2020 drugs, and 31 LT2023 perturbations. The means are 0.4067, 0.3997, and 0.7943. Active-pathway direction accuracy, defined from the top 20 percent of observed absolute enrichment values, is 0.7206, 0.7463, and 0.9596, with 5,000 drug-level bootstrap intervals (Supplementary Note 10 and Supplementary Table S16). These estimates quantify directional agreement across perturbations rather than a single illustrative compound.

Fourteen DKC-specified Hallmark pathways satisfy the prespecified coverage rule in all three datasets. Eligibility is determined from pathway-gene coverage before inspecting correlation magnitude. MYC Targets V1 and Reactive Oxygen Species Pathway are retained as excluded records because they fail the five-HVG coverage rule in the relevant dataset; no missing value is imputed. The cross-dataset pattern is therefore an auditable subset rather than a selection based on a favourable response statistic (Supplementary Fig. S10).

The evidence trace in Fig.~\ref{fig:mechanism}d-f illustrates the audit trail on one held-out LT2023 combination, Alvespimycin plus Panobinostat. DKC entries connect the components to Hsp90, Cdc37, and HDAC targets and to apoptosis, p53, TNF/NF-kappa B, DNA repair, G2/M checkpoint, and E2F-target programs. The predicted pathway signs match the observed signs for all six traced pathways. TXNIP, TCN2, and SLC2A3 are induced in both observed and predicted deltas, whereas TOP2A, NR4A2, RFC3, ZWINT, and MKI67 are suppressed in both. Grey edges in the trace are archived knowledge assertions, gene-set memberships, or statistical associations. They do not establish target activity or causal regulation. The gene and pathway checks leave the dose axis unexamined.

\subsection{Dose ordering is recovered before response magnitude}

\begin{figure}[htbp]
\centering
\includegraphics[width=\textwidth]{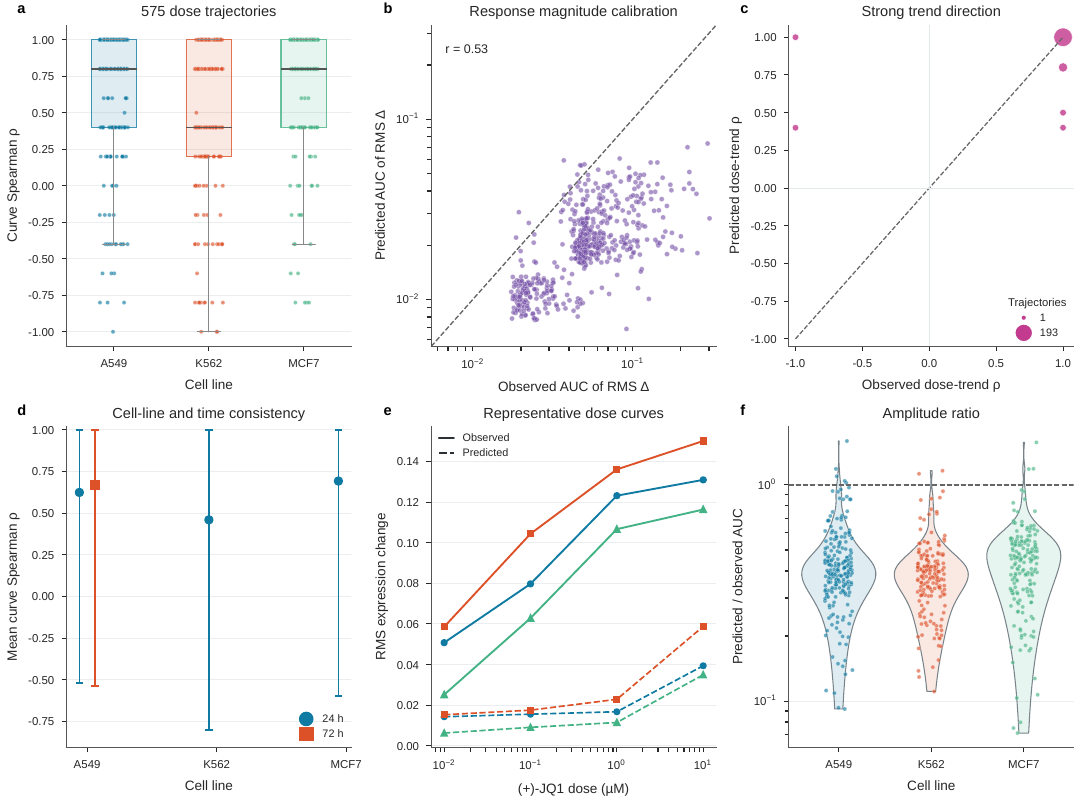}
\caption{Dose ordering and response amplitude across cell lines. Panel a shows curve-level Spearman correlations for 575 trajectories containing at least three dose points across A549, K562, and MCF7. All trajectories are shown; lightly tinted boxes give the median and interquartile range, and whiskers extend to 1.5 times the interquartile range. Panel b compares observed and predicted log-dose AUC of RMS delta on logarithmic axes. Pearson correlation is 0.53 and the dashed line marks identity. Panel c shows predicted versus observed Spearman dose trends for 227 trajectories with an observed absolute trend correlation of at least 0.8. Direction accuracy is 0.9868 and marker area records coincident trajectory counts. Panel d summarizes mean curve correlation by cell line and time; error bars span the 2.5th to 97.5th percentiles. Panel e displays every measured (+)-JQ1 dose point for the three cell lines, with solid lines for observations and dashed lines for predictions. Panel f shows predicted-to-observed AUC ratios for all trajectories over cell-line density outlines. Correlation, ratio, and normalized-expression axes are dimensionless. Source tables retain all trajectories, dose points, group sizes, and interval limits.}
\label{fig:dose}
\end{figure}

Dose response was tested on every trajectory with at least three measured dose points (Fig.~\ref{fig:dose}; Supplementary Fig. S11). The analysis contains 575 trajectories, including 222 in A549, 177 in K562, and 176 in MCF7. Curve-level Spearman correlations show a positive component in each cell line. The log-dose AUC of RMS delta has Pearson correlation 0.53 between observed and predicted trajectories. The scatter lies mainly below the identity line, indicating amplitude shrinkage rather than a loss of dose ordering.

Among the 227 trajectories with an observed dose trend of absolute Spearman correlation at least 0.8, predicted and observed trends occupy the same directional quadrants and direction accuracy is 0.9868. The complete (+)-JQ1 dose curves retain the observed ordering in all three cell lines, while the predicted-to-observed AUC ratios remain mostly below one. Dose ordering is therefore a more reliable property of the current model than quantitative response magnitude. The cell background is the remaining axis, and an independent pharmacogenomic comparison provides an external calibration check.

\subsection{Cell-context ranking and an external calibration boundary}

\begin{figure}[htbp]
\centering
\includegraphics[width=\textwidth]{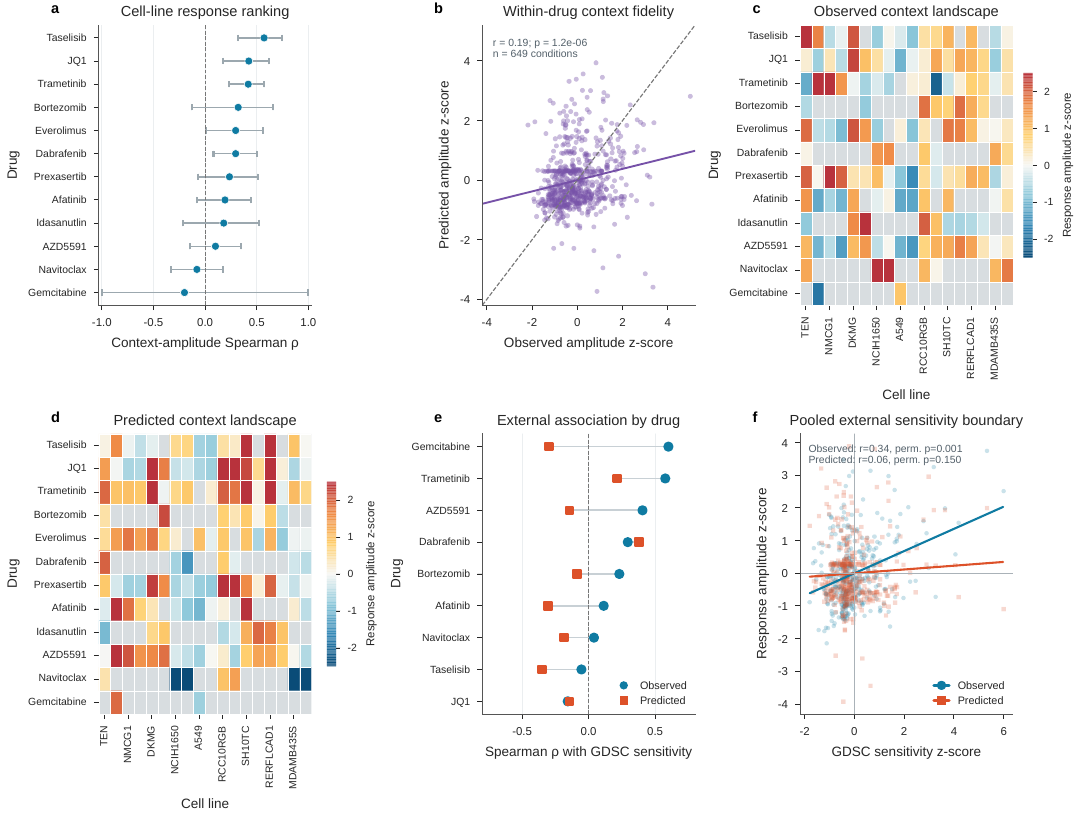}
\caption{Partial recovery of cell-context rankings and an external sensitivity boundary. Panel a shows drug-wise Spearman correlations between observed and predicted RMS delta across cell lines for all 12 MCFT2020 drugs. Horizontal intervals are 95 percent percentile-bootstrap intervals from 2,000 cell-line resamples. Panel b shows within-drug standardized amplitudes for 649 24-hour drug-cell-line conditions. The pooled Pearson correlation is 0.19 with analytical $P=1.2\times10^{-6}$; because conditions are clustered within 12 drugs, this P value is descriptive rather than a cluster-robust significance test. The solid line is an ordinary least-squares fit and the dashed line marks identity. Panels c and d show observed and predicted within-drug context z-scores for 12 drugs and 18 widely measured cell lines, with unmeasured conditions in grey and identical row and column order. Panels e and f compare nine matched drugs and 354 matched drug-cell-line conditions with GDSC sensitivity. The observed relation is $r=0.34$ with permutation $P=0.001$, whereas the predicted relation is $r=0.06$ with permutation $P=0.150$. The external comparison defines a calibration boundary and is not clinical efficacy validation. Source tables retain all conditions, missingness, bootstrap intervals, and external matches.}
\label{fig:context}
\end{figure}

MCFT2020 permits a direct test of context ranking within a drug, a setting in which cell-type-specific inductive priors can be consequential \cite{alsulami2026preprct}. Figure~\ref{fig:context}a includes all 12 drugs and reports drug-wise Spearman correlations between observed and predicted RMS delta across cell lines, with percentile bootstrap intervals from 2,000 resamples (Supplementary Fig. S12). Taselisib, JQ1, and Trametinib have correlations of approximately 0.57, 0.42, and 0.42, respectively, with intervals above zero. After z-scoring within each drug, the 649 measured 24-hour drug-cell-line conditions retain a pooled Pearson correlation of 0.19 with an analytical Pearson $P=1.2\times10^{-6}$. Because these conditions are clustered within 12 drugs, this P value is descriptive and is not a cluster-robust significance test. The paired context landscapes preserve several local high and low response regions, while unmeasured combinations remain explicitly marked.

An independent GDSC comparison defines the scope of this transfer rather than validating clinical efficacy (Supplementary Fig. S13). Cross-dataset drug-response models likewise distinguish predictive transfer from efficacy validation \cite{xia2024transcdr}. For nine matched drugs, the observed transcriptomic amplitude has drug-wise association with GDSC sensitivity and the pooled within-drug relation is $r=0.34$ with permutation $P=0.001$. The corresponding predicted relation is $r=0.06$ with permutation $P=0.150$. The observed external axis is therefore detectable, whereas the current predictions do not reproduce it reliably. This boundary identifies context calibration as an unresolved part of pharmacogenomic generalization. The contribution of each component and the behaviour of the audit stage were then examined directly.

\subsection{Component ablation and the audit trail}

Each component's contribution was tested by ablation under the primary five-fold protocol (Table~\ref{tab:ablation}). All seven settings use the same five folds, preprocessing, backbone, and optimization schedule. Removing teacher feedback lowers delta-DEG Pearson from 0.3544 to 0.3408. Removing Qwen revision and then the structured rubric lowers it to 0.3296 and 0.3214. Removing multi-agent construction and typed DKC fields lowers it further to 0.3079 and 0.2948. Removing the DKC channel gives 0.2706, direction accuracy of 0.6962, negative L2 improvement of -0.0217, and MSE of 0.0059. The monotonic pattern across this protocol is consistent with distinct contributions from review, revision, structured construction, and the knowledge channel (Supplementary Note 11 and Supplementary Figs. S15 and S16).

\begin{figure}[htbp]
\centering
\includegraphics[width=\textwidth]{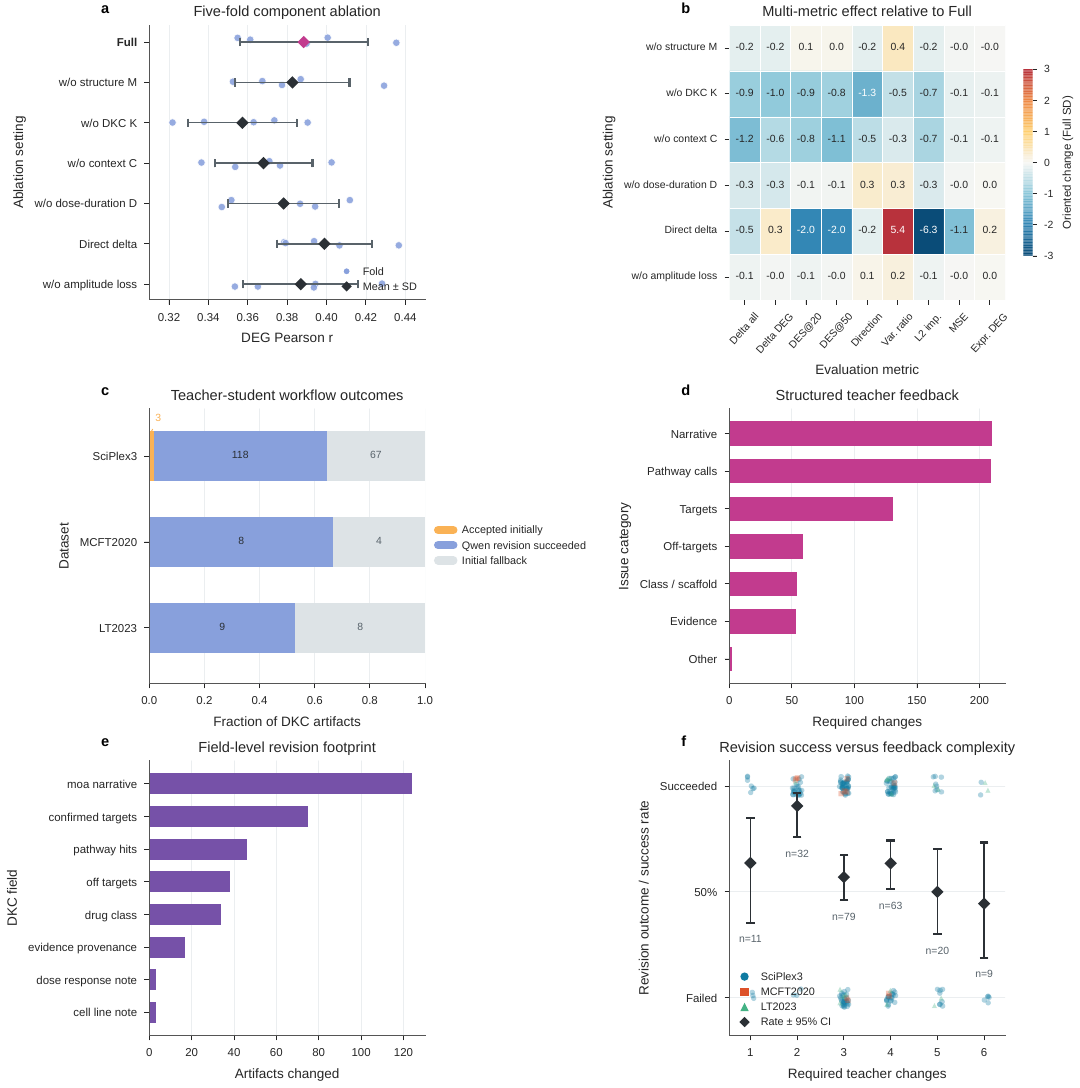}
\caption{Component ablation and auditable DKC refinement. Panel a shows SciPlex3 DEG Pearson correlations for seven settings across five held-out folds in an independently archived common protocol. Panel b orients nine metric effects so positive values are better and scales them by the Full-model fold standard deviation. Variance ratio is scored by distance to one and MSE is reversed; colours are clipped at three Full-model standard deviations for readability, while exact values remain in the source data. Panel c shows the final disposition of 188 SciPlex3, 12 MCFT2020, and 17 LT2023 DKC artifacts. Three pass initially, 135 yield schema-valid Qwen revisions, and 79 use fallback. Panel d groups 718 GPT-5.5 required changes into seven categories. Panel e shows the number of artifacts changed in the eight most frequently revised DKC fields. Panel f relates schema-valid revision success to the number of requested changes for 214 attempts. Black diamonds and error bars show success proportions with Wilson 95 percent intervals. Revision success denotes structural validity, not second-pass teacher acceptance.}
\label{fig:audit}
\end{figure}

Figure~\ref{fig:audit} reports an independently archived common SciPlex3 audit protocol. Its Full setting has DEG Pearson 0.3884, the no-DKC setting has 0.3573, and the no-context setting has 0.3680. Direct delta reaches 0.3989 on DEG Pearson, but its DES20, DES50, L2 improvement, and MSE profile is less favourable. These values are not merged with Table~\ref{tab:ablation}; the two records use different archived protocols and are labelled separately (Supplementary Table S18). This separation follows the broader requirement that biological interpretations remain tied to the evaluated model and protocol \cite{chen2024interpretable}.

The audit data contain 217 DKC artifacts, of which three pass initially, 135 yield schema-valid Qwen revisions, and 79 use deterministic fallback to the normalized initial draft (Supplementary Fig. S14 and Supplementary Table S17). GPT-5.5 records 718 required changes across seven categories. Narrative, pathway calls, and targets account for 210, 209, and 131 requests, respectively. The most frequently changed fields are \texttt{moa\_narrative} in 124 artifacts, \texttt{confirmed\_targets} in 75, and \texttt{pathway\_hits} in 46. Revision success means schema-valid generation only. It does not mean biological correctness or second-pass teacher acceptance.

\begin{table}[htbp]
\centering
\footnotesize
\setlength{\tabcolsep}{1.9pt}
\renewcommand{\arraystretch}{1.08}
\begin{tabular}{@{}l*{9}{c}@{}}
\toprule
Setting & $\rho_{\mathrm{all}}$ & $\rho_{\mathrm{DEG}}$ & DES20 & DES50 & \shortstack{Direction\\accuracy} & \shortstack{Variance\\ratio} & \shortstack{L2\\improvement} & MSE & \shortstack{Expression\\DEG}\\
\midrule
A0 & \shortstack{\textbf{.2449}\\\textbf{$\pm$.0118}} & \shortstack{\textbf{.3544}\\\textbf{$\pm$.0143}} & \shortstack{\textbf{.2258}\\\textbf{$\pm$.0089}} & \shortstack{\textbf{.2584}\\\textbf{$\pm$.0106}} & \shortstack{\textbf{.7906}\\\textbf{$\pm$.0074}} & \shortstack{\textbf{.2322}\\\textbf{$\pm$.0152}} & \shortstack{\textbf{.0547}\\\textbf{$\pm$.0051}} & \shortstack{\textbf{.0034}\\\textbf{$\pm$.0003}} & \shortstack{\textbf{.9609}\\\textbf{$\pm$.0046}}\\
A1 & \shortstack{.2351\\$\pm$.0136} & \shortstack{.3408\\$\pm$.0167} & \shortstack{.2183\\$\pm$.0105} & \shortstack{.2497\\$\pm$.0128} & \shortstack{.7769\\$\pm$.0098} & \shortstack{.2037\\$\pm$.0189} & \shortstack{.0412\\$\pm$.0066} & \shortstack{.0037\\$\pm$.0004} & \shortstack{.9578\\$\pm$.0051}\\
A2 & \shortstack{.2284\\$\pm$.0149} & \shortstack{.3296\\$\pm$.0184} & \shortstack{.2115\\$\pm$.0117} & \shortstack{.2419\\$\pm$.0135} & \shortstack{.7642\\$\pm$.0114} & \shortstack{.1865\\$\pm$.0206} & \shortstack{.0319\\$\pm$.0078} & \shortstack{.0040\\$\pm$.0005} & \shortstack{.9546\\$\pm$.0058}\\
A3 & \shortstack{.2237\\$\pm$.0127} & \shortstack{.3214\\$\pm$.0192} & \shortstack{.2068\\$\pm$.0124} & \shortstack{.2361\\$\pm$.0149} & \shortstack{.7568\\$\pm$.0107} & \shortstack{.1712\\$\pm$.0168} & \shortstack{.0264\\$\pm$.0069} & \shortstack{.0042\\$\pm$.0005} & \shortstack{.9531\\$\pm$.0062}\\
A4 & \shortstack{.2146\\$\pm$.0162} & \shortstack{.3079\\$\pm$.0217} & \shortstack{.1982\\$\pm$.0139} & \shortstack{.2268\\$\pm$.0156} & \shortstack{.7415\\$\pm$.0129} & \shortstack{.1486\\$\pm$.0194} & \shortstack{.0148\\$\pm$.0083} & \shortstack{.0046\\$\pm$.0006} & \shortstack{.9492\\$\pm$.0069}\\
A5 & \shortstack{.2063\\$\pm$.0175} & \shortstack{.2948\\$\pm$.0231} & \shortstack{.1906\\$\pm$.0153} & \shortstack{.2167\\$\pm$.0172} & \shortstack{.7249\\$\pm$.0146} & \shortstack{.1198\\$\pm$.0147} & \shortstack{.0036\\$\pm$.0091} & \shortstack{.0051\\$\pm$.0007} & \shortstack{.9457\\$\pm$.0074}\\
A6 & \shortstack{.1879\\$\pm$.0198} & \shortstack{.2706\\$\pm$.0265} & \shortstack{.1754\\$\pm$.0171} & \shortstack{.2013\\$\pm$.0194} & \shortstack{.6962\\$\pm$.0179} & \shortstack{.0834\\$\pm$.0119} & \shortstack{-.0217\\$\pm$.0108} & \shortstack{.0059\\$\pm$.0008} & \shortstack{.9396\\$\pm$.0081}\\
\bottomrule
\end{tabular}
\caption{SciPlex3 component ablation from the primary five-fold protocol. Values are means and fold standard deviations. A0 is the full model. A1 removes GPT teacher feedback, A2 removes Qwen revision, A3 removes the structured rubric, A4 removes multi-agent DKC construction, A5 removes typed DKC fields, and A6 removes the DKC channel. Rows report delta-all Pearson correlation, delta-DEG Pearson correlation, top-20 overlap, top-50 overlap, direction accuracy, variance ratio, L2 improvement over the no-change predictor, delta MSE, and reconstructed absolute-expression DEG Pearson correlation. Figure~\ref{fig:audit} reports a separate archived common-protocol audit and is not numerically merged with this table.}
\label{tab:ablation}
\end{table}

\section{Discussion}

PerturbScope addresses a prediction task that is a semantic cold start as much as a distribution shift: estimating the transcriptional response to compounds that are absent from training data. The design separates drug-knowledge construction, performed by audited language-model agents, from numerical prediction, performed by a small supervised model under a strict information boundary. Three findings follow. First, across the held-out benchmarks, response direction, gene-set overlap, pathway signs, and dose ordering were recovered more reliably than absolute amplitude, and several cell-context rankings were partially recovered. Second, the knowledge artifacts behind these predictions remain inspectable, and the teacher audit requested changes in most capsules, so the audit statistics measure schema compliance rather than biological correctness. Third, the unresolved parts of the problem are equally structured: low variance ratios, below-identity dose AUC ratios, and the external GDSC comparison identify amplitude and cell-context calibration as the remaining barriers.

The ablation pattern explains part of this behaviour. Removing the knowledge channel causes the largest single degradation, and performance declines monotonically as teacher review, model revision, structured construction, and typed fields are removed in turn. Because the ablated information is precisely the pharmacological semantics that molecular fingerprints do not carry, the pattern is consistent with the semantic cold start account: the knowledge channel contributes where structure-based representations are silent. The prior-plus-residual predictor offers a complementary explanation for why direction precedes amplitude. The train-fold prior carries response structure shared across training conditions, and the residual network adapts that structure to the held-out intervention; under this division, signs and rankings transfer more readily than quantitative amplitude, which remains conservative on the two compound-disjoint benchmarks.

Agentic approaches to virtual-cell modelling are emerging from a different direction. In CellForge, expert agents debate to design and train perturbation models from raw data \cite{tang2025cellforge}. PerturbAgent integrates single-cell analysis and perturbation prediction within one agent workflow \cite{pei2026perturbagent}, and PBio-Agent sequences multi-agent reasoning for perturbation benchmarks \cite{kim2026pbioagent}. In these systems, agents act as model designers, analysts, or reasoners. PerturbScope assigns agents a narrower role: they compile auditable pharmacological knowledge into structured capsules that become input features for a small supervised predictor, a teacher audits every field against a fixed schema, and a strict information boundary keeps all response-derived data away from the language models. Knowledge construction therefore remains inspectable, while numerical learning stays with the predictor.

The audit trail quantifies both the value and the fragility of agent-compiled knowledge. Of the 217 archived capsules, three passed the teacher on the first attempt, 135 were revised into schema-valid form, and 79 fell back to the normalized initial draft; revision success denotes structural validity only. A signed pathway call in a capsule is therefore a traceable, evidence-bearing hypothesis rather than a verified regulatory event, and the gene and pathway associations reported here should be read in the same register. What is stable across the three settings is the recovery of qualitative response structure; what is not yet stable is quantitative amplitude and cross-context transfer. The independently archived protocol behind Fig.~\ref{fig:audit} reinforces the same lesson from the reporting side, because ablation claims remain interpretable only when the training configuration and metric definitions are archived with them \cite{chen2024interpretable}.

Several limits follow from the design rather than from any single result. The reported DKC inputs depend on canonical SMILES and dataset-provided annotations, and online retrieval was disabled, so settings with sparse or contradictory annotations may behave differently. The LT2023 split permits a test combination to share a component with training data, and its high score should not be read as component-disjoint drug transfer. The model predicts condition-level pseudobulk means rather than single-cell distributions, and the single-cell overlays are display references at the level of means. The teacher audit measures schema compliance and revision behaviour, but revised capsules did not pass through a second acceptance step, and the deterministic fallback protects the numerical pipeline from missing artifacts without correcting biological errors. The external drug-sensitivity comparison served as an independent calibration axis and did not validate efficacy.

These limits define the next evaluations. A common prior and a shared metadata policy across datasets would make cross-benchmark gains interpretable; preregistered component-disjoint splits would test the setting that LT2023 cannot; independent knowledge audits with second-pass acceptance would strengthen the audit trail; and prospective perturbations with response-amplitude calibration would test whether direction-level transfer can be converted into quantitative accuracy (Supplementary Note 12 and Supplementary Table S20). The conclusion that follows from the present evidence is bounded. Pharmacological knowledge can be compiled by audited agents and used as inspectable input features under a strict information boundary, and the signal recovered today is the qualitative structure of the response rather than its quantitative amplitude. Treating knowledge construction as an auditable interface, separate from numerical learning, is the element of this design that transfers to agent-based virtual-cell systems more broadly.

\section{Methods}

\subsection{Study design and datasets}

The analysis uses three published benchmarks, SciPlex3, MCFT2020, and LT2023. SciPlex3 is the massively multiplexed chemical transcriptomics screen with 799,317 retained raw cells, three cell lines, four baseline contexts, two time points, four doses, 177 single agents, and 2,293 condition-level records \cite{srivatsan2020massively}. MCFT2020 contains 182,875 cells across 141 cell lines, two time points, seven doses, 12 agents, 165 contexts, and 721 conditions \cite{mcfarland2020multiplexed}. LT2023 contains 63,430 cells in an A549 context, with six single agents and 25 two-agent combinations across 31 conditions \cite{lotfollahi2023predicting}. Conditions with fewer than 30 cells, or without an available matched baseline, are excluded. Condition-level bootstrap pseudobulk profiles are excluded from model fitting in the reported experiments. Condition-level pseudobulks are the independent prediction and evaluation units.

Perturbation identities are assigned to five deterministic folds with split seed 17. In each fold, one perturbation subset is reserved for testing, 15 percent of the remaining identities is used for validation, and the rest is used for training. Every condition associated with a perturbation, across all doses, durations, and cell lines, remains in the same split. SciPlex3 and MCFT2020 are compound-disjoint. LT2023 holds out perturbation identities, including combinations, while allowing a test combination to share a component with training, so the LT2023 task is held-out combination prediction rather than component-disjoint drug transfer (Supplementary Note 2, Supplementary Tables S3 and S4, Supplementary Fig. S3). For SciPlex3, the fold-0 partitions contain 120 training, 21 validation, and 36 test perturbations; the corresponding counts are 8, 1, and 3 in MCFT2020 and 20, 4, and 7 in LT2023. Treated-cell statistics for highly variable gene selection use training identities only, but the complete unperturbed control pool contributes to baseline-feature HVG statistics, which makes this step transductive with respect to baseline features (Supplementary Table S5). Dose and duration vocabularies, and the fold median positive dose, are inferred from complete fold metadata without expression or response values. This transductive baseline-feature boundary is disclosed as such; priors, residual calibration, and early-stopping decisions are fitted on the training and validation portions of each fold and never on test conditions. This design isolates perturbation-specific transfer from systematic variation and shared-identity leakage \cite{wu2025perturbench,vinas2025systema}. No randomization or blinding was applied; the study is a deterministic computational reanalysis of public data with no group allocation and no investigator-mediated measurement.

For the cross-dataset atlas, cells were sampled without replacement by lineage, with 18,000 cells from SciPlex3, 28,895 from MCFT2020, and 8,000 from LT2023. The shared representation used 21,121 common genes, joint library-size normalization, log1p transformation, 3,000 jointly selected highly variable genes, and 50 principal components. Dataset effects were corrected with Harmony before UMAP embedding \cite{mcinnes2018umap,korsunsky2019harmony}. The final UMAP used 80 neighbours, a minimum distance of 0.32, cosine distance, spectral initialization, and random seed 20260801. Lineage colour and dataset marker shape were assigned after embedding; the tissue illustration in Fig.~\ref{fig:atlas}c is an orientation aid rather than a quantitative anatomical model.

\subsection{Pseudobulk delta target}

For cell $n$ and gene $g$, raw counts $x_{ng}$ are library-size normalized to 10,000 and transformed as
\begin{equation*}
z_{ng}=\log_2\!\left(1+10^4\frac{x_{ng}}{\sum_{g'}x_{ng'}}\right).
\end{equation*}
For a condition $i$, treated cells are averaged to obtain $\bar{\mathbf{x}}^{\mathrm{trt}}_i$ and matched control cells from the same context and duration are averaged to obtain $\mathbf{b}_i$. SciPlex3 matches controls by cell line and time; MCFT2020 and LT2023 match on their dataset-specific baseline keys. The target is
\begin{equation*}
\boldsymbol{\Delta}_i=\bar{\mathbf{x}}^{\mathrm{trt}}_i-\mathbf{b}_i,
\end{equation*}
over 3,000 fold-specific highly variable genes. The DEG mask is the union of genes with absolute delta at least 0.3 and the 100 genes with the largest absolute delta. The mask is used for the DEG-aware loss and DEG metrics, test masks are used only for evaluation, and the mask is never passed to a language model (Supplementary Note 1) \cite{zhu2025auprc,nadig2025de}.

\subsection{Teacher-guided DKC construction}

The knowledge stage receives a drug name, canonical SMILES, available dataset annotations, and fixed target and pathway vocabularies. The vocabularies were fixed before model fitting and contain no expression responses. Optional PubChem, ChEMBL, and DrugBank interfaces are present in the implementation but were disabled for the reported runs, and no online retrieval was used. The local student model is Qwen3.5-9B. The Chemist agent records scaffold and chemical class. The Pharmacologist agent combines that card with the permitted annotations to record confirmed targets, confidence, possible off-targets, and a mechanism narrative. The Cartographer agent maps the pharmacology card to the fixed pathway vocabulary and assigns positive, negative, neutral, or unknown states. Released capsules use DKC schema v1 (Supplementary Note 3 and Supplementary Tables S6 to S8).

The capsule stores confirmed and possible targets, signed pathway hits, mechanism text, evidence provenance, and qualitative dose and cell-context notes. Confidence values are restricted to high, medium, low, and none. The capsule contains no expression values. Neither language model receives treated expression, delta labels, fold predictions, or evaluation metrics. Teacher requests were sent through an OpenAI-compatible relay configured with the model identifier gpt-5.5, and the upstream model identity was not independently verified. GPT-5.5 checks the initial artifact against the schema, vocabulary, and review rubric under fixed prompts. Its output contains an accept or revise decision, a review score, and field-level instructions. For a revise decision, Qwen receives the initial capsule, the feedback, permitted annotations, and allowed pathway names, and emits a compact patch. Deterministic merge, normalization, and schema validation produce the final capsule. A failed revision falls back to the normalized initial capsule. Initial capsules, feedback, final capsules, and manifests with checksums are retained. A valid revision is counted as a schema-valid generation and was not submitted to a second GPT-5.5 acceptance step.

Here, knowledge distillation denotes transfer of a constrained, structured artifact rather than transfer of teacher logits or continuous pseudo-labels \cite{gou2021distillation}. This boundary keeps pharmacological assertions inspectable and leaves continuous response estimation to the supervised predictor.

\subsection{Feature channels and predictor}

The molecular channel is a 2,048-bit radius-2 Morgan fingerprint computed from the canonical SMILES with RDKit \cite{morgan1965generation}. The DKC channel contains 1,185 coordinates, comprising 108 target coordinates, 309 signed pathway coordinates, and a 768-dimensional signed-hashing representation of the mechanism narrative. Target confidence maps to weights 1, 0.5, 0.25, and 0. Each pathway has positive, negative, and unknown coordinates; a neutral state is all zero, and missing calls use the zero vector. Component features are averaged for combinations. MolFormer and BGE interfaces are disabled in the reported configurations (Supplementary Note 4 and Supplementary Table S9).

The cell-context channel concatenates matched-control expression over the fold-specific 3,000 genes with available lineage and state markers. The dose-duration channel contains $\ln(1+d)$, dose, squared dose, an indicator above the fold median positive dose, squared $\ln$-dose, a dose-duration interaction, and one-hot duration indicators (Supplementary Note 4). Independent projection towers map the four channels to width 512; each molecular, knowledge, and context tower applies LayerNorm, a linear layer, GELU, dropout, a second linear layer, and GELU, and the dose tower uses an intermediate width of 128. SciPlex3 and MCFT2020 use dropout 0.15 and a smooth output clip of 0.5; LT2023 uses dropout 0.20 and a clip of 0.05. Drug structure and DKC form
\begin{equation*}
\mathbf{h}_{\mathrm{drug}}=\mathbf{h}_M+\mathbf{h}_K,
\end{equation*}
whereas baseline and treatment context form
\begin{equation*}
\mathbf{h}_{\mathrm{ctx}}=\mathbf{h}_C+\mathbf{h}_D.
\end{equation*}
Feature-wise linear modulation conditions the drug state on the context \cite{perez2018film}:
\begin{equation*}
\mathbf{h}^{0}=\mathbf{h}_{\mathrm{drug}}\odot\left(\mathbf{1}+\gamma(\mathbf{h}_{\mathrm{ctx}})\right)+\beta(\mathbf{h}_{\mathrm{ctx}}).
\end{equation*}
Three residual blocks and a linear head produce a residual vector, and raw residual outputs pass through a smooth $c\tanh(\cdot/c)$ clip (Supplementary Note 5 and Supplementary Table S10). The final delta is
\begin{equation*}
\widehat{\boldsymbol{\Delta}}_i=\mathbf{P}_i+\mathbf{R}_i,
\end{equation*}
and the treated profile is $\widehat{\mathbf{x}}^{\mathrm{trt}}_i=\mathbf{b}_i+\widehat{\boldsymbol{\Delta}}_i$.

The prior $\mathbf{P}_i$ is fitted only on the training fold. SciPlex3 uses a mean matched by baseline key and dose with a global mean fallback. MCFT2020 uses a similarity-weighted average of training conditions with penalties for dose and time mismatch and a validation-selected condition mixture. LT2023 uses a ridge model over the binary or summed component design. A validation-fitted scalar residual calibration is applied to SciPlex3 and MCFT2020 when enabled and is disabled for the LT2023 component-ridge configuration; calibration is refitted from validation residuals after each epoch and test deltas never enter the fit (Supplementary Note 6 and Supplementary Table S11).

\subsection{Training objective and optimization}

The regressor contains fewer than 10 million trainable parameters and is trained on the residual target $\mathbf{r}^{*}_i=\boldsymbol{\Delta}_i-\mathbf{P}_i$. The objective combines residual MSE, DEG-aware MSE, cosine direction loss, gene-wise variance matching, per-sample amplitude matching, and RMS-norm matching. SciPlex3 and MCFT2020 use weights 1.0, 0.2, 0.2, 1.0, and 0.5 for the terms after the base MSE. LT2023 uses 1.0, 0.2, 0.1, 0.2, and 0.1. Training uses AdamW \cite{bjorck2021decoupled} with batch size 128, weight decay $10^{-3}$, and gradient-norm clipping at 1.0, cosine warm restarts with $T_0=20$ \cite{tian2023sgd}, and CUDA automatic mixed precision when available. SciPlex3 and MCFT2020 use a learning rate of $3\times10^{-4}$, at most 300 epochs, and patience 40 and 18, respectively, on the validation DEG Pearson monitor. LT2023 uses a learning rate of $1\times10^{-4}$, at most 80 epochs, patience 12, and a composite validation monitor. Checkpoints are selected on the validation monitor, and test conditions are not used for model selection.

The component ablation retrains the full pipeline under the same five folds, preprocessing, backbone, and optimization schedule, removing one component at a time (Table~\ref{tab:ablation}). Split seed 17 controls fold assignment only; model-initialisation and data-loader seeds were not recorded for the historical training runs, and each ablation fold used one deterministic seed from the sequence 2024 to 2028. The reported workflow was run on an NVIDIA RTX 5090 with 32 GB memory and CUDA 13.2, and package versions for the release-rebuild environment are listed in Supplementary Table S19 (Supplementary Note 7 and Supplementary Table S12).

\subsection{Metrics and statistical analysis}

Delta-all and delta-DEG Pearson correlations are computed per condition and averaged across conditions; per-condition correlations that are undefined are omitted from the unweighted mean (Supplementary Table S15). DES20 and DES50 are the overlaps of the predicted and observed sets of 20 and 50 genes with the largest absolute delta. Direction accuracy is computed over positions with observed absolute delta of at least 0.3 (Supplementary Fig. S17). The variance ratio is the global predicted delta variance divided by the observed delta variance and is best when close to one. L2 improvement is the relative MSE reduction over a zero-delta predictor. MSE is computed over all held-out gene-condition pairs. Reconstructed-expression DEG Pearson correlation is computed after adding the predicted delta to the matched baseline. Five-fold summaries are means and fold standard deviations, not random-seed uncertainty. The metric panel separates global fit, differential-expression recovery, rank structure, and amplitude calibration because these properties can disagree \cite{wu2025perturbench,vinas2025systema,zhu2025auprc}. Comparator implementations, adapters, and input conditions for the external baselines are listed in Supplementary Note 8 and Supplementary Table S13; the internal comparators are the zero-delta predictor and the training-fold prior.

Hallmark enrichment uses the Molecular Signatures Database Hallmark collection \cite{liberzon2015hallmark}. Active pathways are the top 20 percent by absolute observed enrichment, and direction intervals use 5,000 drug-level bootstrap resamples. Pathway eligibility for the cross-dataset analysis is determined from a minimum of five covered HVGs before correlations are inspected. The evidence trace records DKC nodes, pathway memberships, and response summaries without causal edge inference. Community structure in the archived trace uses Louvain clustering \cite{blondel2008fast} and false-discovery control uses the Benjamini-Hochberg procedure \cite{benjamini1995controlling}.

Dose trajectories require at least three measured dose points. Curve-level Spearman correlations, RMS-delta AUC, and predicted-to-observed AUC ratios are computed for every trajectory. Cell-context analyses use within-drug z-scores and percentile bootstrap intervals from 2,000 cell-line resamples; the pooled context correlation reports an analytical Pearson P value. GDSC sensitivity, defined as $1-\mathrm{AUC}$, is matched by drug and cell line using the pharmacogenomic resource described by Iorio and colleagues \cite{iorio2016landscape}. Within-drug permutation P values use 1,000 label permutations. Revision-success proportions in the audit summaries use Wilson 95 percent intervals. No clinical efficacy claim is made.

\end{document}